\documentclass[acmsmall]{acmart}

\setcopyright{acmlicensed}
\copyrightyear{2026}
\acmYear{2026}
\acmDOI{XXXXXXX.XXXXXXX}
\acmJournal{JETC}
\acmVolume{1}
\acmNumber{1}
\acmArticle{1}
\acmMonth{1}

\usepackage{booktabs}
\usepackage{multirow}
\usepackage{array}
\newcolumntype{P}[1]{>{\raggedright\arraybackslash}p{#1}}

\AtEndPreamble{%
  \theoremstyle{acmdefinition}
  \newtheorem{remark}[theorem]{Remark}}

\providecommand{\botrule}{\bottomrule}

\newcommand{\figplaceholder}[1]{\fbox{\parbox[c][3.2cm][c]{0.86\linewidth}{\centering\textcolor{red}{#1}}}}
\providecommand{\ket}[1]{\lvert #1\rangle}

\begin{document}

\title{Classical and Quantum Error Correction for Image Transmission Over Quantum Channels: A Comparison at Equal Qubit Cost}

\author{Firdous Kausar}
\affiliation{%
  \institution{Meharry Medical College}
  \department{Department of Computer Science and Data Science, School of Applied Computational Sciences}
  \city{Nashville}
  \state{TN}
  \country{USA}}

\author{Hafiz M. Asif}
\authornote{Corresponding author.}
\email{h.asif@squ.edu.om}
\affiliation{%
  \institution{Sultan Qaboos University}
  \department{Department of Electrical and Computer Engineering}
  \city{Muscat}
  \country{Oman}}

\author{Mayasa Al-Hinai}
\affiliation{%
  \institution{Sultan Qaboos University}
  \department{Department of Electrical and Computer Engineering}
  \city{Muscat}
  \country{Oman}}

\author{Kamran Abid}
\affiliation{%
  \institution{University of the Punjab}
  \department{Institute of Electrical
Electronics Computer Engineering}
  \city{Lahore}
  \country{Pakistan}}
  
\renewcommand{\shortauthors}{Kausar et al.}

\begin{abstract}
Several studies transmit a compressed image over a quantum channel by mapping each bit to a qubit and protecting the bits with a quantum error-correcting code. The payload is classical, and the receiver measures every qubit in one basis. This paper investigates which kind of code protects such an image better at equal qubit cost, measured in extra qubits per payload bit. We show that under amplitude and phase damping with transversal $X$-basis readout, the link acts on the measured string as a binary symmetric channel for any encoding, so quantum and classical codes can be compared on one channel. At the codeword level, the $[[144,12,12]]$ bivariate bicycle code is compared with repetition codes of equal cost, and rate-$1/3$ polar codes with three-fold repetition. At the image level, JPEG-coded blocks from three medical image datasets are sent with uniform or importance-guided selective protection, and each scheme is scored by whether a classifier returns the same label before and after transmission. At a damping parameter of 0.12, twelve-fold repetition fails about 360 times less often than the quantum code at equal cost. A $\mathrm{BCH}(255,131)$ code with about 0.95 extra qubits per payload bit keeps the class-balanced agreement above 0.998 on all three test sets. Full quantum protection costs about 12 for a slightly lower agreement, and selective quantum protection at about 3 reaches 0.435 to 0.879. Importance maps select blocks better than pixel variance, but selection rarely improves on uniform classical protection of equal cost. The results concern classical payloads with single-basis readout and make no statement about quantum codes for quantum data.
\end{abstract}



\received{XX Month XXXX}
\received[revised]{XX Month XXXX}
\received[accepted]{XX Month XXXX}

\maketitle

\section{Introduction}\label{sec:intro}

Quantum networks are expected to carry classical data as well as quantum states \cite{kimble2008,wehner2018}. A line of recent work studies image transmission over a noisy quantum channel. The image is compressed with a standard codec, each bit of the compressed stream is mapped to a qubit, and the qubits are protected by a quantum error-correcting code \cite{jayasinghe2025el,jayasinghe2025alg,jayasinghe2026cous}. Some of these studies report that a small quantum code gives better image quality than a classical channel code of similar bandwidth \cite{jayasinghe2025el}. Section~\ref{sec:related} examines how these comparisons were made.  In an earlier study we used local pixel variance to select image blocks for QLDPC protection and evaluated reconstruction quality under amplitude damping with PSNR and SSIM, using a phenomenological model of the codes \cite{alhinai2026}. Here we revisit that selection rule and ask how much protection it provides for classical image bits when the comparison accounts for the number of transmitted qubits.

The payload in this setting is a classical bit string, and the receiver measures every qubit in one fixed basis. A quantum code is built to protect an unknown quantum state against bit flips and phase flips at once \cite{shor1995,calderbank1996}. A classical payload read in one basis is disturbed by one of the two error types only. This raises a plain question that the studies above leave open. For the same number of transmitted qubits, does a quantum code protect an image better than a classical code whose bits are sent one per qubit? The classical schemes send product states of $X$-basis eigenstates, the quantum scheme sends entangled codewords, and both are read out qubit by qubit in the $X$ basis.

We answer it for amplitude and phase damping. The quantum code is the $[[144,12,12]]$ bivariate bicycle code \cite{bravyi2024}, a current candidate for low-overhead quantum memory. The classical codes have been standard for decades: repetition codes and Bose--Chaudhuri--Hocquenghem (BCH) codes \cite{bose1960,hocquenghem1959}. Cost is counted in extra qubits per payload bit. The test images are medical, and success is judged by whether an independent classifier gives the same label before and after transmission. The contributions are as follows.

\begin{itemize}
\item We prove that for the damping channel with error-free transversal readout in the $X$ basis, the measured string of any transmitted state equals its noiseless value with each bit flipped independently with a known probability (Proposition~\ref{prop:twirl} and Corollary~\ref{cor:bsc}). The link is a binary symmetric channel, and simulating it through the Pauli twirl is exact.
\item At the codeword level and equal cost, a 12-fold repetition code fails about 360 times less often than the quantum code at $\gamma=0.12$ (Section~\ref{sec:codeword}).
\item At the image level, on the full test sets of three datasets and under an analysis plan fixed in advance, a BCH code with under one extra qubit per payload bit keeps the class-balanced classifier agreement above 0.998. Selective quantum protection at three times that cost reaches between 0.435 and 0.879, and full quantum protection at twelve times that cost gives a slightly lower agreement than the BCH code (Section~\ref{sec:image}).
\item Importance-guided block selection beats variance-based selection with every code we tried. Against uniform protection with a classical code of equal cost it was not better with the primary evaluator, and it was better by at most 0.02 on one whole test set with the second (Section~\ref{sec:selection}).
\end{itemize}

The scope of these statements is narrow by design. They concern classical payloads, classical codewords sent as product states, and single-qubit measurement in one basis. Quantum codes remain the only way to protect quantum states, for example in entanglement distribution or between quantum processors, and nothing here bears on that use.

\section{Related Work}\label{sec:related}

Quantum image representations such as FRQI \cite{le2011} and NEQR \cite{zhang2013} were designed for image processing on a quantum computer. Transmission studies map a compressed classical bitstream onto qubits. Jayasinghe et al. encoded JPEG and HEIF images with a three-qubit code and compared the result with a rate-$1/3$ polar code \cite{jayasinghe2025icce,jayasinghe2025el}. The three-qubit code is the quantum form of the three-fold repetition code. The authors note that it corrects bit flips only \cite{jayasinghe2025icce}, and one of the studies names it the three-qubit repetition code \cite[Sec.~3.3.2]{jayasinghe2025alg}. Later work moved the encoding to the frequency domain with the quantum Fourier transform \cite{jayasinghe2025alg} and introduced a complex-valued orthogonal unitary superposition encoding \cite{jayasinghe2026cous}, in both cases with a three-qubit code, and two further studies add semantic processing \cite{jayasinghe2026tvt,jayasinghe2026tcom}. In our earlier study, QLDPC protection was applied to high-variance blocks under amplitude damping, and each coding scheme was represented by an effective error probability and a scaling rule in place of an explicit code and decoder \cite[Appendix~A]{alhinai2026}.

Table~\ref{tab:related} summarizes how these studies compare quantum and classical systems. In \cite{jayasinghe2026cous} the classical baseline is a rate-$1/3$ polar code over additive white Gaussian noise (AWGN) \cite[Sec.~3.9]{jayasinghe2026cous}. The quantum system uses a composite channel of bit flips, phase flips, depolarization, amplitude damping and phase damping, and the signal-to-noise ratio sets the total error probability that is shared among the five processes \cite[Sec.~3.4]{jayasinghe2026cous}. The authors describe this quantum model as an abstraction that ``does not correspond to a single specific physical channel'' \cite[p.~12]{jayasinghe2026cous}. The same split between a Gaussian classical channel and a composite quantum channel is used in \cite{jayasinghe2026ojcoms}, whose authors state that the two channel models are ``not assumed to be physically equivalent'' \cite[p.~10597]{jayasinghe2026ojcoms}. In \cite{jayasinghe2025alg} the classical baseline uses binary phase-shift keying and a rate-$1/3$ polar code, and the figure captions state that the three compared systems were evaluated under the same bandwidth and channel conditions. The paper does not describe the noise model of the classical link, and it gives no formula from the signal-to-noise ratio to the total error probability of the quantum channel \cite[Secs.~3.5.3 and~4]{jayasinghe2025alg}. Cost is matched as the number of transmitted symbols per information bit: three qubits for the three-qubit code against three coded bits for the rate-$1/3$ polar code \cite[Sec.~3.9]{jayasinghe2026cous}. In the notation of Section~\ref{sec:schemes} this is $\kappa=2$. None of the studies includes a classical repetition code.

\begin{table}[t]
\centering
\caption{How earlier studies of quantum image transmission compare quantum and classical systems. }\label{tab:related}
\footnotesize
\setlength{\tabcolsep}{3pt}
\begin{tabular}{@{}P{0.14\textwidth}P{0.17\textwidth}P{0.16\textwidth}P{0.17\textwidth}P{0.15\textwidth}P{0.09\textwidth}@{}}
\toprule
Study & Quantum-side coding & Classical baseline & Quantum channel & Classical channel & Classical repetition \\
\midrule
Jayasinghe et al. \cite{jayasinghe2025el} & Three-qubit code & Polar, rate $1/3$ & Random qubit noise & Not specified & No \\
Jayasinghe et al. \cite{jayasinghe2025alg} & Three-qubit code with quantum Fourier transform & Polar, rate $1/3$ & Mix of five noise types & Not specified & No \\
Jayasinghe and Fernando \cite{jayasinghe2026cous} & Three-qubit code & Polar, rate $1/3$ & Mix of five noise types & AWGN & No \\
Jayasinghe et al. \cite{jayasinghe2026ojcoms} & None; polar and LDPC, rate $1/2$ & Polar, rate $1/2$ & Mix of five noise types & AWGN & No \\

Al-Hinai et al.~\cite{alhinai2026} & Selective QLDPC and quantum polar, both modeled & Classical LDPC, modeled
& Effective error probability for each damping level & Same probabilities & No \\

This work & $[[144,12,12]]$ QLDPC & Repetition; BCH & \multicolumn{2}{p{0.32\textwidth}}{Damping with $X$ readout: the same binary symmetric channel for all codes} & Yes \\
\botrule
\end{tabular}
\end{table}

Low-density parity-check codes were introduced by Gallager \cite{gallager1962}. Their quantum counterparts include hypergraph product codes \cite{tillich2014} and lifted product codes \cite{panteleev2021degenerate,panteleev2022}; Breuckmann and Eberhardt survey the field \cite{breuckmann2021}. The bivariate bicycle codes of Bravyi et al. combine low-weight checks with high rate, an example being the $[[144,12,12]]$ code \cite{bravyi2024}. Belief propagation alone performs poorly on degenerate quantum codes \cite{poulin2008}, and an ordered statistics post-processing step \cite{fossorier1995} gives the BP--OSD decoder \cite{panteleev2021degenerate,roffe2020}.

On the classical side, Shannon's theorem gives the highest rate at which a noisy channel can carry bits reliably \cite{shannon1948}, and Holevo's theorem gives the corresponding rate for classical bits over a quantum channel \cite{holevo1998}, for which explicit capacity-achieving codes are known \cite{wilde2013}. BCH codes \cite{bose1960,hocquenghem1959} and the Golay code \cite{golay1949} are textbook block codes with algebraic decoders \cite{macwilliams1977}. Unequal error protection dates back to Masnick and Wolf \cite{masnick1967}, and stronger protection for a diagnostic region of interest is an established idea for classical channels \cite{wu2002,lo2009}.

We are not aware of a study that compares a decoded quantum code with classical codes at equal qubit cost for image payloads.

\section{System Model}\label{sec:model}

\subsection{Source Coding and Block Structure}

Let $X\in\{0,\dots,255\}^{H\times W}$ be a grayscale medical image with $H$ and $W$ multiples of eight. The image is partitioned into $L=HW/64$ non-overlapping $8\times 8$ blocks indexed by $i\in\{1,\dots,L\}$. Each block is compressed with baseline JPEG \cite{wallace1992} at a fixed quality factor. We set the restart interval to one block, which resets the DC predictor at every block. Each block is then decodable on its own, and a bit error cannot propagate beyond the block in which it occurs. The compressed representation of block $i$ is a bit string $\mathbf{b}_i\in\{0,1\}^{B_i}$, where the length $B_i$ grows with the detail in the block.

\subsection{Bit-to-Qubit Mapping and Readout}

Each bit to be transmitted, whether a payload bit or a parity bit of a classical code, is sent on one qubit in the Hadamard basis, as in the adaptive multi-qubit encoding of \cite{alhinai2026}. A string of $N$ bits $(b_1,\dots,b_N)$ is prepared as
\begin{equation}
\ket{\Psi}=H^{\otimes N}\ket{b_1\cdots b_N}=\bigotimes_{j=1}^{N}\frac{\ket{0}+(-1)^{b_j}\ket{1}}{\sqrt{2}}. \label{eq:amqe}
\end{equation}
The receiver measures every qubit in the $X$ basis, which is the same as applying $H^{\otimes N}$ and measuring in the computational basis. The unprotected bits and the classical codewords are therefore sent as product states of $X$-basis eigenstates. One qubit carries one bit, and no entangling gate is needed at either end. Blocks protected by the quantum code are sent as entangled codewords (Section~\ref{sec:quantumscheme}) and are read out in the same fixed $X$ basis, qubit by qubit.

\subsection{Channel Model}

Each transmitted qubit passes through a memoryless channel. Amplitude damping with parameter $\gamma\in[0,1]$ has the Kraus operators
\begin{equation}
E_0=\begin{pmatrix}1&0\\0&\sqrt{1-\gamma}\end{pmatrix},\qquad
E_1=\begin{pmatrix}0&\sqrt{\gamma}\\0&0\end{pmatrix}, \label{eq:ad}
\end{equation}
and phase damping with parameter $\lambda\in[0,1]$ has
\begin{equation}
F_0=\begin{pmatrix}1&0\\0&\sqrt{1-\lambda}\end{pmatrix},\qquad
F_1=\begin{pmatrix}0&0\\0&\sqrt{\lambda}\end{pmatrix}. \label{eq:pd}
\end{equation}
The first noise model is amplitude damping alone ($\lambda=0$), as in \cite{alhinai2026}. The second is the composition of both channels, which captures relaxation and pure dephasing together \cite{nielsen2010}. For a single-qubit density matrix $\rho$ with entries $\rho_{ab}$, the composite channel gives
\begin{equation}
\setlength{\arraycolsep}{2pt}
\mathcal{N}_{\gamma,\lambda}(\rho)=\begin{pmatrix}\rho_{00}+\gamma\rho_{11} & \sqrt{(1-\gamma)(1-\lambda)}\,\rho_{01}\\ \sqrt{(1-\gamma)(1-\lambda)}\,\rho_{10} & (1-\gamma)\rho_{11}\end{pmatrix}. \label{eq:composite}
\end{equation}

\begin{proposition}[Unprotected bit error probability]\label{prop:pu}
A source bit $b$ sent as $H\ket{b}$ through $\mathcal{N}_{\gamma,\lambda}$ and recovered by a Hadamard gate followed by a computational-basis measurement is received in error with probability
\begin{equation}
p_u(\gamma,\lambda)=\frac{1}{2}\left(1-\sqrt{(1-\gamma)(1-\lambda)}\right), \label{eq:pu}
\end{equation}
independently of $b$.
\end{proposition}
\begin{proof}
For $b\in\{0,1\}$ the input state has $\rho_{00}=\rho_{11}=1/2$ and $\rho_{01}=\rho_{10}=(-1)^b/2$. Let $\rho'=\mathcal{N}_{\gamma,\lambda}(\rho)$. An error occurs when the output is projected onto $H\ket{1-b}$, with probability $\tfrac12\left(\rho'_{00}+\rho'_{11}\right)-(-1)^b\rho'_{01}$. Substituting \eqref{eq:composite} gives $\tfrac12-\tfrac12\sqrt{(1-\gamma)(1-\lambda)}$.
\end{proof}

For amplitude damping alone the expression agrees with the error probability given for this readout in \cite[Appendix~A]{ciampini2021}. In that case $p_u\approx\gamma/4$ at small $\gamma$, and $p_u$ ranges from $0.005$ at $\gamma=0.02$ to $0.031$ at $\gamma=0.12$. The probability that an unprotected block contains at least one bit error is
\begin{equation}
\varepsilon_i^{\mathrm{u}}=1-\left(1-p_u\right)^{B_i}. \label{eq:epsu}
\end{equation}
A block with altered bits can still pass the JPEG syntax check and can decode to the same pixels, so this is an upper bound on the probability that its pixels are wrong. Blocks with long bit strings are the most exposed, and they are also the most expensive to protect.

\subsection{Equivalent Classical Channel}\label{sec:bsc}

The two damping channels are not Pauli channels. Their Pauli twirl is the Pauli channel with probabilities
\begin{equation}
p_X=p_Y=\frac{\gamma}{4},\qquad p_Z=\frac{1}{2}-\frac{\gamma}{4}-\frac{1}{2}\sqrt{(1-\gamma)(1-\lambda)}. \label{eq:twirl}
\end{equation}
We checked \eqref{eq:twirl} by twirling the Kraus operators numerically, and the largest deviation was $6\times 10^{-17}$. A Pauli twirl is an approximation in general. For the readout used here it is exact.

\begin{proposition}[Exact twirl under $X$ readout]\label{prop:twirl}
Let an $n$-qubit state $\rho$ pass through $\mathcal{N}_{\gamma,\lambda}^{\otimes n}$, or through $n$ copies of the Pauli channel \eqref{eq:twirl}, and let every qubit then be measured in the $X$ basis without error. The joint distribution of the $n$ outcomes is the same in both cases, for every $\rho$.
\end{proposition}
\begin{proof}
The projector onto the outcome $s\in\{+1,-1\}^{n}$ is $\Pi_s=2^{-n}\sum_{a\in\{0,1\}^{n}}\big(\prod_{i}s_i^{a_i}\big)X^{a}$ with $X^{a}=\bigotimes_i X^{a_i}$, so the distribution is fixed by the expectation values of the operators $X^{a}$. In the Heisenberg picture $\mathcal{N}_{\gamma,\lambda}$ maps the identity to itself and $X$ to $\sqrt{(1-\gamma)(1-\lambda)}\,X$, by \eqref{eq:composite}. The Pauli channel maps $X$ to $(1-2p_Y-2p_Z)X$, and $1-2p_Y-2p_Z=\sqrt{(1-\gamma)(1-\lambda)}$ by \eqref{eq:twirl}. Both channels therefore multiply the expectation value of $X^{a}$ by the same factor $\left[(1-\gamma)(1-\lambda)\right]^{|a|/2}$, where $|a|$ is the number of ones in $a$.
\end{proof}

The two channels also act identically on $Y$. They differ on $Z$, which the damping channel maps to $(1-\gamma)Z+\gamma I$ and the Pauli channel maps to $(1-\gamma)Z$. The proposition therefore does not extend to repeated syndrome extraction with ancilla qubits or to noise during an encoding circuit.

\begin{corollary}[Binary symmetric channel]\label{cor:bsc}
Under the conditions of Proposition~\ref{prop:twirl}, let $\mathbf{s}_0\in\{0,1\}^{n}$ be the random string that the measurement would return for the state $\rho$ without noise. The string measured after the channel is distributed as $\mathbf{s}_0\oplus\mathbf{e}$, where the bits of $\mathbf{e}$ are independent of $\mathbf{s}_0$ and of each other, and each equals one with probability $p_u(\gamma,\lambda)$.
\end{corollary}
\begin{proof}
Under the Pauli channel \eqref{eq:twirl}, an $X$ error leaves the outcome of an $X$-basis measurement unchanged, and a $Y$ or a $Z$ error flips it. Each outcome is therefore flipped independently with probability $p_Y+p_Z=p_u$, whatever the state. Proposition~\ref{prop:twirl} carries the statement over to the damping channel.
\end{proof}

The corollary holds for product states and for entangled codewords. It can also be seen directly. Let $M_b=\tfrac12\left(I+(-1)^bX\right)$, $b\in\{0,1\}$, be the two operators of the $X$ measurement. In the Heisenberg picture the damping channel maps $I$ to $I$ and $X$ to $(1-2p_u)X$, so it maps $M_b$ to $(1-p_u)M_b+p_uM_{1-b}$. This is an ideal $X$ measurement whose outcome is then flipped with probability $p_u$, and the tensor product over the qubits gives independent flips for any input state. For Pauli channels this reduction is standard; the depolarizing channel with single-basis readout, for example, induces a binary symmetric channel \cite{dutton2012}. For one qubit under amplitude damping, the flip probability and the capacity of a fixed-basis readout were given in \cite[Appendix~A]{ciampini2021}. Proposition~\ref{prop:twirl} adds that the same holds exactly for any input state of $n$ qubits, entangled codewords included, under the composite damping channel, which is not a Pauli channel. With this readout the quantum link is a binary symmetric channel with crossover probability $p_u$, and its capacity is $1-h(p_u)$ bits per qubit, where $h$ is the binary entropy function \cite{shannon1948}. Any encoder induces a distribution on the noiseless readout string, which then passes through this channel, so an entangled encoder cannot exceed that rate with this receiver. Product states of $X$ eigenstates realize any chosen input string, so the rate is achievable. Reliable transmission of the bits, in the limit of long codes, therefore needs at least
\begin{equation}
\kappa_{\min}=\frac{h(p_u)}{1-h(p_u)} \label{eq:kappamin}
\end{equation}
extra qubits per payload bit, and this bound applies to every code read out in this way, classical or quantum. It bounds the cost of sending bits reliably. It is not a bound on the cost of preserving a classifier label, which can survive some bit errors. At $\gamma=0.12$ and $\lambda=0$ the flip probability is $p_u=0.031$, the capacity is 0.80 and $\kappa_{\min}=0.25$. Other signal states and collective measurements can raise the rate of classical bits over a quantum channel \cite{holevo1998} and are outside the scope of this paper.

\section{Compared Protection Schemes}\label{sec:schemes}

\subsection{Cost Measure}

Every scheme sends the $B=\sum_i B_i$ payload bits of an image on $Q\ge B$ qubits. We measure its cost by the number of extra qubits per payload bit,
\begin{equation}
\kappa=\frac{Q-B}{B}. \label{eq:kappa}
\end{equation}
An unprotected image has $\kappa=0$, and the total number of qubits per payload bit is $Q/B=1+\kappa$. The classical side information described in Section~\ref{sec:receiver} is not counted in $\kappa$.

\subsection{Quantum Code}\label{sec:quantumscheme}

Blocks protected by the quantum code are encoded with a Calderbank--Shor--Steane QLDPC code with parameters $[[n,k,d]]$ and rate $R=k/n$, defined by sparse check matrices $H_X$ and $H_Z$ with $H_XH_Z^{\mathsf T}=0$. We use a code from the lifted product family in its bivariate bicycle form \cite{panteleev2021degenerate,bravyi2024}, for which
\begin{equation}
H_X=\left[\,A\;\middle|\;B\,\right],\qquad H_Z=\left[\,B^{\mathsf T}\;\middle|\;A^{\mathsf T}\,\right], \label{eq:bb}
\end{equation}
where $A$ and $B$ are sums of powers of two commuting cyclic shift matrices. We use the $[[144,12,12]]$ code of Bravyi et al. \cite{bravyi2024}, with rate $R=k/n=1/12$. With $S_\ell$ the $\ell\times\ell$ cyclic shift matrix, $x=S_{12}\otimes I_{6}$ and $y=I_{12}\otimes S_{6}$, the code is defined by
\begin{equation}
A=x^{3}+y+y^{2},\qquad B=y^{3}+x+x^{2}. \label{eq:polys}
\end{equation}
Every check has weight six. We verified numerically that $H_XH_Z^{\mathsf T}=0$ and that both check matrices have rank 66, which gives $k=144-132=12$ logical qubits; the distance $d=12$ is taken from \cite{bravyi2024}. Our earlier study \cite{alhinai2026} modeled a rate-$1/2$ configuration with parameters $[[n,n/2,d]]$ and $d\approx 12$, patterned on the $[[144,12,12]]$ code. We extend it to investigate the construction of the codes. In this work, we use the $[[144,12,12]]$ code of Bravyi et al.~\cite{bravyi2024} itself. Its rate is $12/144=1/12$, so it sends 12 qubits for each data bit, whereas the earlier model assumed two. We estimate its logical failure probability by decoding sampled error patterns with BP--OSD.

A data bit depends on the $Z$-type errors of its codeword alone, so the receiver needs only the $X$-type checks $H_X$, whose values it computes from the measured string. They are decoded with BP--OSD \cite{panteleev2021degenerate,roffe2020}, with the prior $p_u$ on every qubit. We write $P_L(\gamma,\lambda)$ for the probability that at least one of the 12 logical bits of a codeword is flipped after decoding. The cost of protecting block $i$ is
\begin{equation}
c_i=n\left\lceil B_i/k\right\rceil-B_i, \label{eq:cost}
\end{equation}
in qubits. Per payload bit this is 11 when $B_i$ is a multiple of 12 and more otherwise, because of the padding. A 13-bit block, for example, costs about 21 extra qubits per bit. Summed over the blocks of an image, uniform quantum protection cost between 11.8 and 12.0 extra qubits per payload bit on the test sets (Table~\ref{tab:image}).

Uniform quantum protection encodes every block. Selective quantum protection encodes a subset of blocks under the budget $C(\rho)=\rho\sum_i c_i$, with $\rho\in\{0.1,0.25,0.5\}$, and sends the other blocks unprotected. Blocks are taken in decreasing order of an importance weight, and a block that no longer fits in the remaining budget is skipped. Four weights are compared. The Grad-CAM weight is the mean over the block of a saliency map \cite{selvaraju2020} computed for the image by a classifier at the sender. The fixed-map weight is the mean Grad-CAM map of the training images, so it is the same for every image. The variance weight is the pixel variance of the block, the rule of \cite{alhinai2026}. The shuffle weight is a random order and serves as a control.

\begin{remark}[The quantum code under $X$ readout]\label{rem:coset}
For the $[[144,12,12]]$ code with its logical qubits prepared as in \eqref{eq:amqe}, the noiseless $X$-basis string $\mathbf{s}$ of a codeword satisfies the 66 independent constraints $H_X\mathbf{s}=0$. The 12 data bits label a coset of the row space of $H_Z$ inside the kernel of $H_X$, and the string is uniformly distributed over the $2^{66}$ members of that coset. The randomness lies in the choice of a string within the coset, and it cannot be assigned to 66 particular qubits. A flip pattern in the row space of $H_Z$ leaves the data bits unchanged. A pattern in the kernel of $H_X$ outside that row space changes them without violating any check, and it has weight at least $d=12$. A decoder that returns an estimate $\hat{\mathbf{e}}$ with the observed syndrome fails when the residual $\mathbf{e}\oplus\hat{\mathbf{e}}$ is such a pattern, so an error $\mathbf{e}$ of weight below 12 can still lead to a failure. Only 66 independent constraints act on the 144 measured bits, whereas a classical $[144,12]$ code can impose 132.
\end{remark}

\subsection{Classical Codes}\label{sec:classicalscheme}

A classical code maps the payload bits to a longer bit string, and every bit of that string is sent on its own qubit as in \eqref{eq:amqe}, so a classical codeword is a product state of $X$-basis eigenstates. By Corollary~\ref{cor:bsc} each received bit is flipped independently with probability $p_u$.

The $r$-fold repetition code sends each bit $r$ times and decodes by majority vote, at $\kappa=r-1$. We use $r=3$ and $r=5$ at the image level and $r=12$ at the codeword level, where it has the cost of the quantum code. For $r=12$ a tie of six against six is broken by a fair coin.

A binary BCH code \cite{bose1960,hocquenghem1959} of length $n_c$ with $k_c$ data bits corrects every pattern of up to $t$ flips with an algebraic decoder \cite{macwilliams1977}. We use three codes of length 255. $\mathrm{BCH}(255,163)$, $\mathrm{BCH}(255,131)$ and $\mathrm{BCH}(255,115)$ have 92, 124 and 140 parity bits, correct $t=12$, 18 and 21 flips, and have minimum distances 25, 37 and 43, at $\kappa=0.56$, 0.95 and 1.22. The probability that more than $t$ of the 255 bits of a codeword are flipped at $\gamma=0.12$, from the binomial distribution with $p_u$ from \eqref{eq:pu}, is $5.6\times10^{-2}$, $4.4\times10^{-4}$ and $1.9\times10^{-5}$. The decoder is a bounded-distance decoder. When more than $t$ bits of a codeword are flipped, it either reports a failure, in which case the receiver keeps the received data bits uncorrected, or it returns a wrong codeword. This rule was fixed before the runs. The payload bits of all protected blocks of an image are coded as one stream, and the last codeword is shortened. The quantum code is packed block by block, which adds the padding in \eqref{eq:cost}. For the three BCH codes used here the designed distance is the true minimum distance \cite{wambach1993}.

For a comparison at the cost of the quantum code we also use a $[144,12,48]$ code obtained by repeating each bit of an extended Golay codeword \cite{golay1949} six times. It is decoded to the nearest of its 4,096 codewords, with ties broken at random.

Selective variants protect a subset of blocks, chosen by the same four weights, and send the rest unprotected. Selective three-fold repetition is run at $\kappa=1.0$, selective five-fold repetition at $\kappa=2.0$, and selective $\mathrm{BCH}(255,131)$ at the cost of uniform $\mathrm{BCH}(255,163)$ on each image, $\kappa\approx 0.56$.

\subsection{Receiver}\label{sec:receiver}

The receiver decodes each block with a JPEG decoder. A block whose bit string violates the JPEG syntax is marked as lost and is concealed by distance-weighted interpolation from its decoded neighbors. A block with flipped bits that still parses is decoded as it is, and we call it silently wrong. A classical side channel, assumed error-free, carries one mask bit and an 11-bit length for each block. It is identical for every scheme and is not counted in $\kappa$. It amounts to 12 bits per block, or 768 bits for a PneumoniaMNIST image and 3,072 bits for a BRISC or RSNA Pneumonia image, which is 14\%, 15\% and 19\% of the mean payload on the three test sets. The payload $B_i$ of a block holds its entropy-coded bits, from the DC code to the end-of-block code. The JPEG header, the restart markers and the padding bits after each block are not sent through the channel and are not counted. The quality factor, the standard tables and the image size are agreed in advance, and the block boundaries come from the side channel.

\section{Experimental Setup}\label{sec:setup}

\subsection{Datasets}

Table~\ref{tab:datasets} lists the datasets. PneumoniaMNIST \cite{yang2023} contains pediatric chest radiographs from \cite{kermany2018}, labeled as pneumonia or normal, and is distributed at $28$, $64$, $128$ and $224$ pixels. Its $64\times 64$ version matches the image size of \cite{alhinai2026}. It has no region labels. The RSNA Pneumonia Detection Challenge dataset \cite{shih2019}, here called RSNA Pneumonia, contains 30,000 frontal chest radiographs from the NIH ChestX-ray8 collection \cite{wang2017}. Radiologists drew bounding boxes around lung opacities that may indicate pneumonia, which gives an expert region for each positive image. It adds region labels to the chest X-ray evaluation for the same disease as PneumoniaMNIST. BRISC \cite{fateh2025} provides contrast-enhanced T1-weighted brain MR images with four classes (glioma, meningioma, pituitary tumor and no tumor) and pixel-wise tumor masks, and it adds a second modality. We use its three tumor classes, for the reasons given in Section~\ref{sec:dataprep}.

Large images lose small findings when they are downsampled. BRISC images are therefore used at $128\times 128$ pixels, where the median tumor covers 1.3\% of the image. RSNA Pneumonia images are stored at $1024\times 1024$ pixels and resized to $128\times 128$. At this size the union of the opacity boxes covers a median 8.1\% of the image, or 32 of 256 blocks, and the shorter side of a box spans a median 3.1 blocks. Before training we fixed the rule that $224\times 224$ would replace $128\times 128$ if it raised the validation AUC of the evaluator by more than 0.02. It raised it by 0.004 at about three times the training time, so $128\times 128$ was kept.

\begin{table}[t]
\centering
\caption{Datasets used in the evaluation. Used counts are after the cleaning steps of Section~\ref{sec:dataprep}.}\label{tab:datasets}
\footnotesize
\begin{tabular}{@{}P{0.16\textwidth}P{0.26\textwidth}P{0.32\textwidth}P{0.16\textwidth}@{}}
\toprule
Dataset & Modality and task & Images & Region labels \\
\midrule
PneumoniaMNIST \cite{yang2023} & Chest X-ray; pneumonia or normal & 5,856; used 4,698 / 524 / 624 (train / validation / test) & None \\
RSNA Pneumonia \cite{shih2019} & Chest X-ray; lung opacity or no opacity & 30,000 from 12,274 patients; used 20,563 / 4,625 / 4,496 (train / validation / test), split by patient & Radiologist bounding boxes \\
BRISC \cite{fateh2025} & Contrast-enhanced T1 brain MR; glioma, meningioma or pituitary tumor & 6,000; used 3,312 / 585 / 860 (train / validation / test) & Pixel-wise tumor masks \\
\botrule
\end{tabular}
\end{table}

\subsection{Data Preparation}\label{sec:dataprep}

PneumoniaMNIST images are used at $64\times 64$ pixels with the official splits. Eight images occur in both the training and the validation split, as ten training rows, and these rows are removed from the training split. This leaves 4,698 training images (1,214 normal and 3,484 pneumonia), 524 validation images and 624 test images. No test image occurs in another split. The classes are unbalanced, and a classifier that always predicts pneumonia reaches 62.5\% accuracy on the test split, so we report AUC, sensitivity and specificity next to accuracy.

BRISC images are converted to grayscale. About half of the files are stored as RGB, but none of them contains color. Identical files are found through their SHA-256 hashes. Seven groups of identical images span the training and test splits, and we remove their nine training copies so that the test split stays unchanged. We also keep a single copy of each remaining duplicate group in the training split, which removes 36 files. Each image is cropped to the bounding box of the head, padded to a square and resized to $128\times 128$ pixels. The crop removes the black background and padding, whose extent differs between classes, and it cuts no tumor pixel in any image. Masks receive the same crop, are resized with nearest-neighbor interpolation and are binarized at half intensity, because the distributed masks have soft edges. A class-stratified 15\% of the cleaned training split serves as the validation split.

We exclude the no-tumor class because its file format reveals the label. All glioma files are $512\times 512$ pixels, while 821 of the 1,198 no-tumor files have other sizes. A decision tree that sees only the original width, height and padding of a file separates no-tumor from tumor test images with a balanced accuracy of 0.909, where chance is 0.5. Cropping to the head does not remove this cue. In 354 no-tumor files of $216\times 369$ pixels the head appears compressed horizontally, with a median width-to-height ratio of 0.63 for axial and 0.55 for coronal slices, against 0.89 and 0.85 for $512\times 512$ no-tumor files of the same planes. A probe that sees only the height, width, aspect ratio and area of the cropped head still reaches a balanced accuracy of 0.809. Correcting the aspect ratio would need a scale factor that the dataset does not document, and removing the affected files would remove 77 of the 140 no-tumor test images. The three tumor classes give 3,312 training, 585 validation and 860 test images. Every test image has an expert tumor mask, and the test images are the same 860 files as the official segmentation test split.

For RSNA Pneumonia we use the consensus labels of the challenge. An image is positive when its consensus label contains a lung opacity box and negative otherwise, so the negative class holds both normal radiographs and radiographs with other findings. The 29,684 images with a consensus label comprise 7,106 positive, 9,790 normal and 12,788 other-finding images, and the 316 images without one are excluded. The images come from 12,274 patients, and 4,810 of these patients contribute more than one image. The data are therefore split by patient, so that no patient appears in more than one split. After the exclusion, 29,684 images from 12,233 patients remain. A patient counts as positive if any of their images shows an opacity, and the patients are split 70/15/15 with stratification on this label. The training, validation and test splits hold 20,563, 4,625 and 4,496 images from 8,563, 1,835 and 1,835 patients, with opacity shares of 0.239, 0.254 and 0.228. The images are stored as JPEG inside the DICOM files, so our own compression acts on images that were compressed once before. Because every metric uses the image after our own compression as its reference, this affects all schemes equally.

Film projection is a second cue in RSNA Pneumonia. The share of opacity images is 0.405 among anteroposterior (AP) films, which are often acquired at the bedside, and 0.100 among posteroanterior (PA) films. A score that uses only the projection reaches a test AUC of 0.713 [0.698, 0.728]. The main comparison is therefore also reported for AP and PA films separately (Section~\ref{sec:image}).

\subsection{Models}\label{sec:models}

The sender model that produces the Grad-CAM map is a ResNet-18 \cite{he2016}, with the stride of its first convolution set to one and its max-pooling layer removed, so that the last feature map has one cell per $8\times 8$ image block. The primary evaluator is a DenseNet-121 \cite{huang2017}, trained separately with a different random seed and never used to build an importance map. A second evaluator, an EfficientNet-B0 \cite{tan2019}, is trained with a third seed to check that the conclusions do not depend on one model. All classifiers start from ImageNet weights and are trained on images that have passed once through JPEG compression at quality factor 75, or fine-tuned on such images in the case of the PneumoniaMNIST sender and primary evaluator, with AdamW, a weight decay of $10^{-4}$, a batch size of 64 and a cosine learning-rate schedule. The checkpoint with the highest validation AUC is kept. The DenseNet-121 was named the primary evaluator before the second one was trained. Table~\ref{tab:clean} gives their AUC, accuracy, sensitivity and specificity on the reference test images.

\begin{table}[t]
\centering
\caption{Performance of the classifiers on the reference test images, which are the test images after JPEG compression and without channel errors. Brackets give the 95\% bootstrap interval of the AUC. The positive class is pneumonia for PneumoniaMNIST and opacity for RSNA Pneumonia. BRISC values are macro averages over the three classes.}\label{tab:clean}
\footnotesize
\begin{tabular}{@{}P{0.21\textwidth}llll@{}}
\toprule
Model & AUC & Accuracy & Sensitivity & Specificity \\
\midrule
\multicolumn{5}{@{}l}{\textit{PneumoniaMNIST}} \\
ResNet-18 (sender) & 0.986 [0.976, 0.993] & 0.939 & 0.985 & 0.863 \\
DenseNet-121 (primary) & 0.990 [0.984, 0.995] & 0.944 & 0.992 & 0.863 \\
EfficientNet-B0 (second) & 0.975 [0.960, 0.988] & 0.929 & 0.992 & 0.825 \\
\midrule
\multicolumn{5}{@{}l}{\textit{BRISC}} \\
ResNet-18 (sender) & 0.997 [0.994, 0.999] & 0.978 & 0.976 & 0.989 \\
DenseNet-121 (primary) & 0.999 [0.998, 1.000] & 0.987 & 0.987 & 0.994 \\
EfficientNet-B0 (second) & 1.000 [0.999, 1.000] & 0.984 & 0.984 & 0.992 \\
\midrule
\multicolumn{5}{@{}l}{\textit{RSNA Pneumonia}} \\
ResNet-18 (sender) & 0.865 [0.854, 0.877] & 0.775 & 0.802 & 0.767 \\
DenseNet-121 (primary) & 0.874 [0.862, 0.885] & 0.784 & 0.787 & 0.783 \\
EfficientNet-B0 (second) & 0.879 [0.868, 0.890] & 0.756 & 0.852 & 0.728 \\
\botrule
\end{tabular}
\end{table}

\subsection{Evaluation Metric}

Let $X_m$ be the $m$-th image after JPEG compression and decoding without channel errors, $\hat{X}_m$ its reconstruction after transmission, $f_{\mathrm{ev}}$ the evaluator and $M$ the number of images. We call the following quantity the diagnosis agreement rate. It compares two outputs of the same classifier and does not use the reference annotation, so it measures whether a prediction is retained and not whether it is correct:
\begin{equation}
\mathrm{DAR}=\frac{1}{M}\sum_{m=1}^{M}\mathbf{1}\!\left[f_{\mathrm{ev}}(\hat{X}_m)=f_{\mathrm{ev}}(X_m)\right]. \label{eq:dar}
\end{equation}
It separates the effect of the channel from the errors the classifier already makes on clean images. A featureless image is not neutral for a trained classifier, which assigns it to a fixed class, so plain agreement rewards destroyed images of that class. We therefore report the class-balanced agreement
\begin{equation}
\mathrm{DAR}_{\mathrm{cb}}=\frac{1}{K}\sum_{c=1}^{K}\mathrm{DAR}_c, \label{eq:darcb}
\end{equation}
where $\mathrm{DAR}_c$ is the agreement over the images whose reference label is $c$ and $K$ is the number of classes. The reference label of an image is the label that the evaluator assigns to its reference image $X_m$, and not the dataset label. If the classifier assigns the same label to every reconstructed image, the class-balanced agreement across the dataset is $1/K$, provided all $K$ reference classes are represented. We also report the shares of blocks that arrive intact, are concealed, or are silently wrong. A block is intact when its received bit string equals the transmitted one, concealed when the bit string violates the JPEG syntax, and silently wrong when it differs from the transmitted one and still parses. These tests act on bits and not on pixels. A silently wrong block need not change any pixel value, and how often it does was not measured, so its share is an upper bound on the accepted blocks with wrong pixels.

\subsection{Simulation and Statistics}

Table~\ref{tab:params} lists the parameters. The channel and the codes are simulated by Monte Carlo sampling in Python 3.11. Each bit sent without the quantum code, coded or not, is flipped independently with probability $p_u$, which is exact by Corollary~\ref{cor:bsc}. For the quantum code, $10^{6}$ codewords are simulated once for each noise level under the Pauli channel \eqref{eq:twirl} and the 12-bit flip pattern of each is stored. A protected block draws its codewords from this pool with replacement. The decoder is the BP--OSD decoder of the \texttt{ldpc} package, version 2.4.1 \cite{roffe2020}, with min-sum belief propagation, a scaling factor of 0.9, a serial schedule and at most 1,000 iterations, followed by ordered statistics decoding with the combination-sweep method of order 10. These settings were chosen by a rule fixed before a sensitivity check on 100,000 paired samples. The BCH encoder and decoder were written for this study and passed their unit tests before any simulation, correcting all test patterns of weight up to $t$ and reporting failures above $t$. The unit tests check four things for each of the three codes. The generator polynomial, built from the minimal polynomials of $\alpha,\dots,\alpha^{2t}$ over $\mathrm{GF}(2^{8})$ with the primitive polynomial $x^{8}+x^{4}+x^{3}+x^{2}+1$, has degree $n_c-k_c$, and $t$ is the largest value that gives this $k_c$. Systematic encoding of random messages, at full length and shortened, gives words whose $2t$ syndromes are all zero. The decoder corrects 300 random error patterns of weight 1 to $t$ exactly, half of them on shortened words. With more than $t$ errors it reports a failure or returns a wrong codeword, and failures do occur. A separate script corrected every one of 10,000 further patterns of weight up to $t$ per code. To save time, the image simulations do not run the decoder for a codeword with at most $t$ flips and take it as corrected, and they run the decoder for every codeword with more than $t$ flips. This shortcut was checked before the test run against the full decoder on 100,000 random codewords per code, half of them shortened, with 0 to $t$ errors, and the two agreed in every case.

The quantum-code simulation was cross-checked with Qiskit Aer 0.18.4 \cite{qiskitaer} and Qiskit 2.6.3 \cite{qiskit2024} in a separate software environment, with tolerances fixed before the runs. For one unprotected qubit under the damping channel without twirling, the exact flip probability agrees with \eqref{eq:pu} to $10^{-16}$ at all eight values of $\gamma$, for $\lambda=0$ and $\lambda=0.05$. For the $[[144,12,12]]$ code under the Pauli channel \eqref{eq:twirl}, the stabilizer method of Aer with $10^{6}$ shots gives 111 codeword failures at $\gamma=0.08$ and 1,583 at $\gamma=0.12$, against 106 and 1,557 in our pools (Fisher's exact test, $p=0.79$ and $p=0.66$). For the $[[7,1,3]]$ code and the nine-qubit surface code, an exact density-matrix calculation gives the same logical failure probability under the damping channel and under its twirl, to rounding error, as Proposition~\ref{prop:twirl} states. The code and the result files are available at \url{https://github.com/firdous3679/classical-vs-quantum-ecc-image-transmission}.

The classical schemes use the same channel draws as the quantum schemes. Confidence intervals at the 95\% level are obtained by bootstrap resampling over images with 2,000 resamples and the percentile method \cite{efron1979}, and differences between schemes are paired. The hypotheses of each comparison and the handling of decoder failures were specified before the corresponding run. Intervals for $P_L$ are exact Clopper--Pearson intervals. 

The image-level comparison of Sections~\ref{sec:image} to~\ref{sec:fates} uses the full test sets of 624 PneumoniaMNIST, 860 BRISC and 4,496 RSNA Pneumonia images. Each image is transmitted 20 times at each noise level, with mean payloads of 5,557, 20,502 and 16,566 bits, and the value of an image is its mean over the 20 runs. The analysis was pre-specified. The primary analysis is at $\gamma=0.12$ with the DenseNet-121 evaluator and tests two hypotheses. H1 states that uniform $\mathrm{BCH}(255,131)$ gives a higher class-balanced agreement than selective quantum protection with Grad-CAM at $\rho=0.25$, and it is supported when the 95\% interval of the paired difference lies above zero. H2 states that uniform $\mathrm{BCH}(255,131)$ is not worse than uniform quantum protection, and it is supported when the lower end of that interval lies above $-0.01$. The main claim is considered confirmed only if H1 and H2 hold on all three datasets. The secondary analyses cover the second evaluator, the other noise levels, uniform against selective classical schemes, importance maps against the variance and shuffle weights, the AP and PA films of RSNA Pneumonia, three-fold repetition against $\mathrm{BCH}(255,163)$ and against selective quantum protection, and an exact McNemar test on one outcome per image, which is whether at least 11 of its 20 runs agree. The comparison includes 21 schemes.

Classifier checkpoints, the block-selection rule, the primary operating point and the classical codes were chosen on the training and validation splits, the classical codes in a pilot on 50 PneumoniaMNIST, 30 BRISC and 40 RSNA Pneumonia validation images. The test splits were used to report the performance of the classifiers on reference images (Table~\ref{tab:clean}) and to evaluate the transmission schemes. The quantum schemes were evaluated on the test splits first, and the classical schemes were then evaluated on the same test images under the pre-specified analysis described above. The codeword-level comparison uses no image data.

\begin{table}[t]
\centering
\caption{Simulation parameters.}\label{tab:params}
\footnotesize
\setlength{\tabcolsep}{3pt}
\begin{tabular}{@{}P{0.30\columnwidth}P{0.62\columnwidth}@{}}
\toprule
Parameter & Value \\
\midrule
Image size & $64\times 64$ (PneumoniaMNIST); $128\times 128$ (BRISC, RSNA Pneumonia) \\
Source coder & Baseline JPEG, quality factor 75, restart interval of one block \\
Error detection and concealment & JPEG syntax only; distance-weighted interpolation from decoded neighbors \\
Evaluators & DenseNet-121 (primary), EfficientNet-B0 (second) \\
Amplitude damping $\gamma$ & 0.005, 0.01, and 0.02 to 0.12 in steps of 0.02 \\
Phase damping $\lambda$ & 0 \\
Readout & Error-free $X$-basis measurement of every qubit \\
Quantum code & Bivariate bicycle $[[144,12,12]]$ \cite{bravyi2024}, check weight 6 \\
Quantum decoder & BP--OSD (\texttt{ldpc} 2.4.1); min-sum, scaling factor 0.9, serial schedule, at most 1,000 iterations; OSD combination sweep, order 10 \\
Classical codes & Repetition with $r=3$, 5 and 12; $\mathrm{BCH}(255,163)$, $\mathrm{BCH}(255,131)$ and $\mathrm{BCH}(255,115)$ with bounded-distance decoding; rate-$1/3$ polar codes at the codeword level only \\
Importance weights & Grad-CAM, fixed map, variance, shuffle \\
\botrule
\end{tabular}
\end{table}

\section{Results}\label{sec:results}

All results are for amplitude damping alone, $\lambda=0$.

\subsection{Logical Failure Rate of the Code}\label{sec:pl}

\begin{figure}[t]
\centering
\IfFileExists{pl_curve.png}{\includegraphics[width=0.75\linewidth]{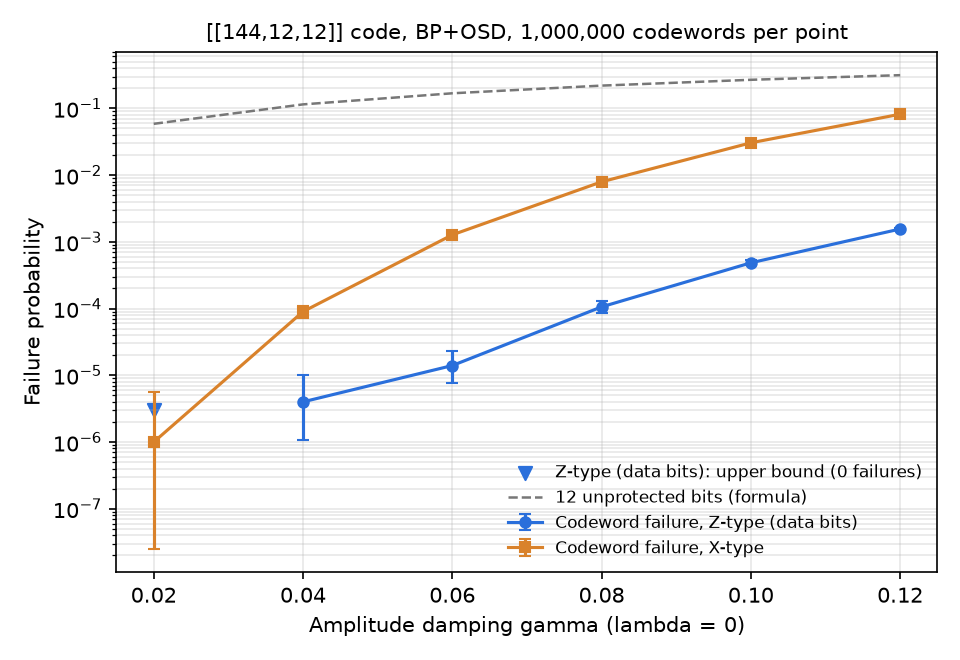}}{\figplaceholder{Upload pl\_curve.png to the project.}}
\caption{Codeword failure rate of the $[[144,12,12]]$ code under BP--OSD decoding against the damping parameter, with $10^{6}$ codewords per point and $\lambda=0$. $Z$-type failures are those that affect the data bits. Bars are two-sided 95\% Clopper--Pearson confidence intervals, the triangle marks the one-sided 95\% upper confidence limit at $\gamma=0.02$, where no failure was observed, and the dashed line is the probability that at least one of 12 unprotected bits is flipped.}\label{fig:pl}
\end{figure}

Fig.~\ref{fig:pl} gives the codeword failure rate $P_L$ for the data bits, from $10^{6}$ codewords per noise level. It is $4.0\times10^{-6}$, $1.4\times10^{-5}$, $1.06\times10^{-4}$, $4.85\times10^{-4}$ and $1.56\times10^{-3}$ at $\gamma=0.04$, 0.06, 0.08, 0.10 and 0.12, and the Clopper--Pearson 95\% interval at $\gamma=0.12$ is [$1.48\times10^{-3}$, $1.64\times10^{-3}$]. At $\gamma=0.12$ a protected group of 12 bits is corrupted with probability $1.56\times 10^{-3}$, against 0.314 for 12 unprotected bits, at twelve times the number of qubits. No failure was observed in $10^{6}$ codewords at $\gamma=0.005$, $0.01$ and $0.02$. For zero observed failures in one million trials, the one-sided 95\% upper confidence limit of $P_L$ is $3.0\times10^{-6}$. $X$-type failures do not affect the data bits in this encoding. They are between 20 and 90 times more frequent and appear in Fig.~\ref{fig:pl} for completeness. An imperfect readout was examined at the code level only, with $10^{5}$ codewords per setting. When each measured bit is flipped with probability $q$, the codeword failure rate at $\gamma=0.12$ rises from $1.56\times 10^{-3}$ to $1.9\times 10^{-3}$, $4.0\times 10^{-3}$ and $7.8\times 10^{-3}$ for $q=0.001$, 0.005 and 0.01, while the flip rate of an unprotected bit rises from 0.031 to 0.032, 0.036 and 0.040. Telling the decoder the value of $q$ changed these rates little. No image was transmitted with these settings.

\subsection{Codeword-Level Comparison at Equal Cost}\label{sec:codeword}

Table~\ref{tab:codeword} compares codes on a group of 12 payload bits at $\gamma=0.12$. The quantum code and the 12-fold repetition code both send 144 qubits. The repetition code loses the group with probability $4.3\times10^{-6}$, against $1.56\times10^{-3}$ for the quantum code, a factor of about 360. The $[144,12,48]$ code is far below both. Five-fold repetition, at about a third of the cost, comes within a factor of about two of the quantum code. Remark~\ref{rem:coset} points to one reason: under $X$ readout only half of the redundancy of the quantum code constrains the errors. The remark does not fix the failure rate, which also depends on the number of harmful low-weight error patterns and on the BP--OSD decoder. Twelve-fold repetition has the same minimum distance of 12 as the quantum code, so the gap does not come from the distance. An optimal decoder for the measured string of the quantum code was not tested.

\begin{table}[t]
\centering
\caption{Probability that a group of 12 payload bits is received with at least one error, at $\gamma=0.12$ and $\lambda=0$. The repetition values are exact. The value for the quantum code is from Section~\ref{sec:pl}. The polar values are simulated with $10^{6}$ codewords per code under successive cancellation (SC) decoding, for 12 payload positions drawn at random for each codeword (see the text). For the code of length 1,024 no failure was observed, and the entry is the one-sided 95\% upper confidence limit. The value for the $[144,12,48]$ code is a union bound, and no failure occurred in $10^{6}$ simulated codewords.}\label{tab:codeword}
\footnotesize
\setlength{\tabcolsep}{3pt}
\begin{tabular}{@{}P{0.50\columnwidth}ll@{}}
\toprule
Code & $\kappa$ & Group failure \\
\midrule
No protection & 0 & 0.314 \\
Three-fold repetition & 2 & $3.3\times10^{-2}$ \\
Polar $(64,21)$, SC & 2.05 & $2.2\times10^{-4}$ \\
Polar $(256,85)$, SC & 2.01 & $3.0\times10^{-6}$ \\
Polar $(1024,341)$, SC & 2.00 & $<3.0\times10^{-6}$ \\
Five-fold repetition & 4 & $3.4\times10^{-3}$ \\
Quantum $[[144,12,12]]$ with BP--OSD & 11 & $1.56\times10^{-3}$ \\
Twelve-fold repetition & 11 & $4.3\times10^{-6}$ \\
Classical $[144,12,48]$ & 11 & at most $3.7\times10^{-21}$ \\
\botrule
\end{tabular}
\end{table}

\begin{figure}[t]
\centering
\includegraphics[width=0.75\linewidth]{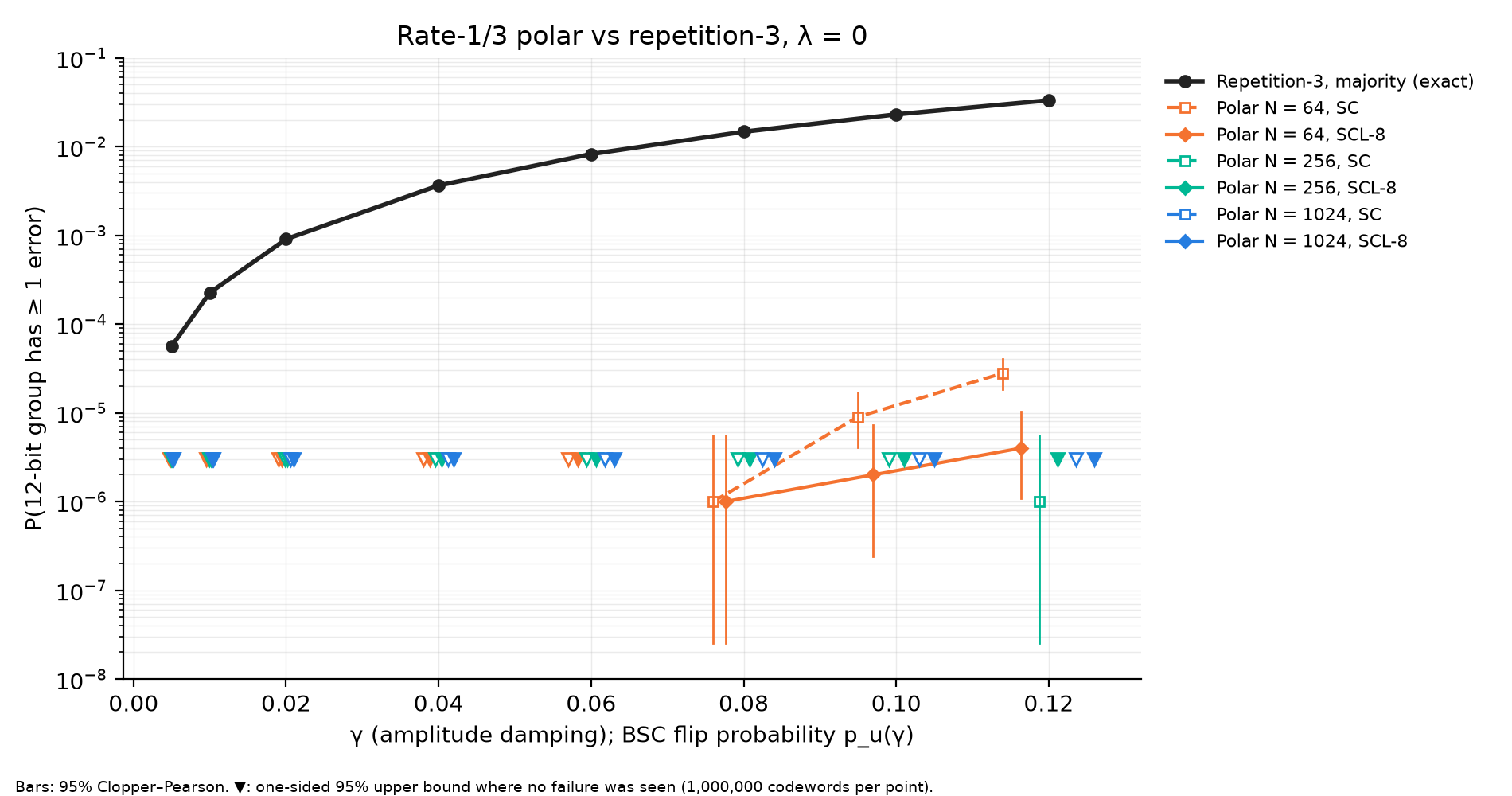}
\caption{Probability that a group of 12 payload bits has at least one error against the damping parameter $\gamma$, for rate-$1/3$ polar codes and three-fold repetition on the binary symmetric channel of this paper, with $10^{6}$ codewords per point and $\lambda=0$. The group is the aligned group of the plan fixed in advance, which for length 64 is payload positions 0 to 11.}\label{fig:polar}
\end{figure}

Two earlier studies report the three-qubit code ahead of a rate-$1/3$ polar code on a simulated quantum link \cite{jayasinghe2025icce,jayasinghe2025el}. Under bit flips the three-qubit code is three-fold repetition, so we made the same comparison on the binary symmetric channel of Corollary~\ref{cor:bsc}, with polar codes \cite{arikan2009} of rate $1/3$ and block lengths 64, 256 and 1,024 (Table~\ref{tab:codeword} and Fig.~\ref{fig:polar}). They were decoded by SC and by successive-cancellation list (SCL) decoding with list size 8 and no cyclic redundancy check \cite{tal2015}. The frozen sets were built once for each length from the Bhattacharyya parameters at $p_u=0.031$ and used at all noise levels, with $10^{6}$ codewords per point. The decision rule was specified before the run. At $\gamma=0.12$ three-fold repetition loses a group of 12 payload bits with probability $3.33\times10^{-2}$. The shortest polar code under SC decoding has at least one wrong bit among its 21 payload bits with probability $2.55\times10^{-4}$, with 95\% interval [$2.25\times10^{-4}$, $2.88\times10^{-4}$]. Three-fold repetition has at least one wrong bit among 21 payload bits with probability $5.75\times10^{-2}$, about 225 times higher, at $\kappa=2.00$ against 2.05. The plan fixed in advance scored one aligned group of 12 consecutive payload bits for each codeword, chosen at random among the complete groups. A codeword of length 64 holds one complete group, payload positions 0 to 11, which are the 12 information bits with the lowest channel indices. This group failed with probability $2.80\times10^{-5}$ [$1.86\times10^{-5}$, $4.05\times10^{-5}$]. Most decoding errors fall in the nine payload bits outside it, so this value is specific to those positions. As an additional measure that does not depend on the positions, we report the failure of 12 distinct payload positions drawn uniformly at random for each codeword. It is computed from a second run with the same seeds. It gives $2.19\times10^{-4}$ [$1.91\times10^{-4}$, $2.50\times10^{-4}$], about 150 times below the repetition value, and this is the value in Table~\ref{tab:codeword}. The mean bit error rate of the payload is $4.34\times10^{-5}$, against $2.82\times10^{-3}$ for repetition. Under SCL decoding the codeword error rate is $2.24\times10^{-4}$ and the random-position group fails with probability $1.88\times10^{-4}$. At length 256 the codeword error rate is $3.0\times10^{-6}$ under SC and $2.0\times10^{-6}$ under SCL decoding. At length 1,024 no codeword failed, so the one-sided 95\% upper confidence limit of the rate is $3.0\times10^{-6}$. Under the rule fixed in advance the polar code is ahead at every noise level, block length and decoder. The same holds for the codeword error, the bit error rate and the random-position group, which are additional measures. We could not reproduce the reported order on this channel. The comparison is a benchmark for the receiver of this paper. It does not model the channels or the receivers of the earlier studies, so it does not show why their ranking differs.

\subsection{Image-Level Comparison}\label{sec:image}

Table~\ref{tab:primary} gives the primary analysis. H1 and H2 hold on all three test sets, so both criteria fixed in advance were met. These test sets had been used in earlier experiments of this study (Section~\ref{sec:setup}). Uniform $\mathrm{BCH}(255,131)$, at $\kappa\approx 0.95$, is ahead of selective quantum protection with Grad-CAM at $\rho=0.25$ by 0.121, 0.564 and 0.282, at about a third of the cost. It is also ahead of uniform quantum protection, by 0.004, 0.014 and 0.017, at about one twelfth of the extra qubits, and these intervals exclude zero. The second evaluator gives the same result. Both hypotheses also hold at every other noise level with both evaluators, and for the AP and PA films of RSNA Pneumonia taken separately, where the H1 difference with the primary evaluator is 0.259 [0.249, 0.269] and 0.396 [0.380, 0.411].

\begin{figure}[t]
\centering
\IfFileExists{cc_test_agreement_vs_cost_v2.png}{\includegraphics[width=\linewidth]{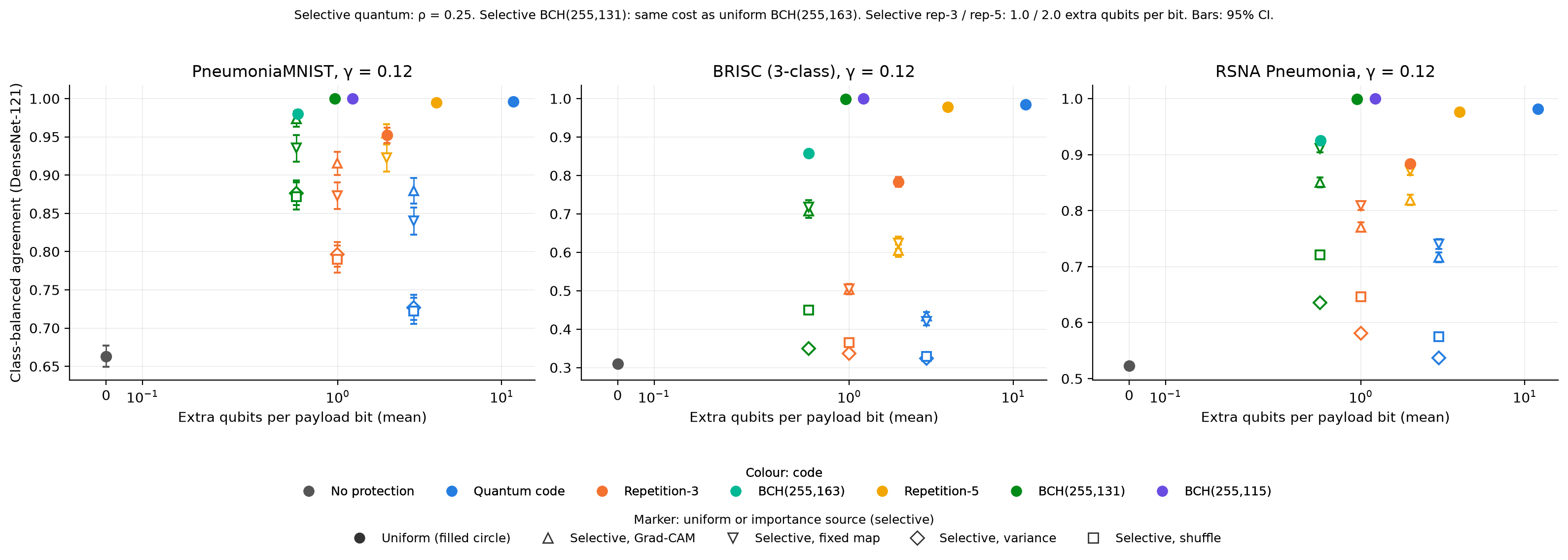}}{\figplaceholder{Upload cc\_test\_agreement\_vs\_cost\_v2.png to the project.}}
\caption{Class-balanced agreement on the test images against the mean cost $\kappa$ at $\gamma=0.12$ and $\lambda=0$, with the DenseNet-121 evaluator. Color gives the code, and marker shape gives uniform protection or the importance weight of a selective scheme. Bars are 95\% bootstrap intervals.}\label{fig:cost}
\end{figure}

\begin{figure}[t]
\centering
\IfFileExists{cc_test_agreement_vs_gamma_v2.png}{\includegraphics[width=\linewidth]{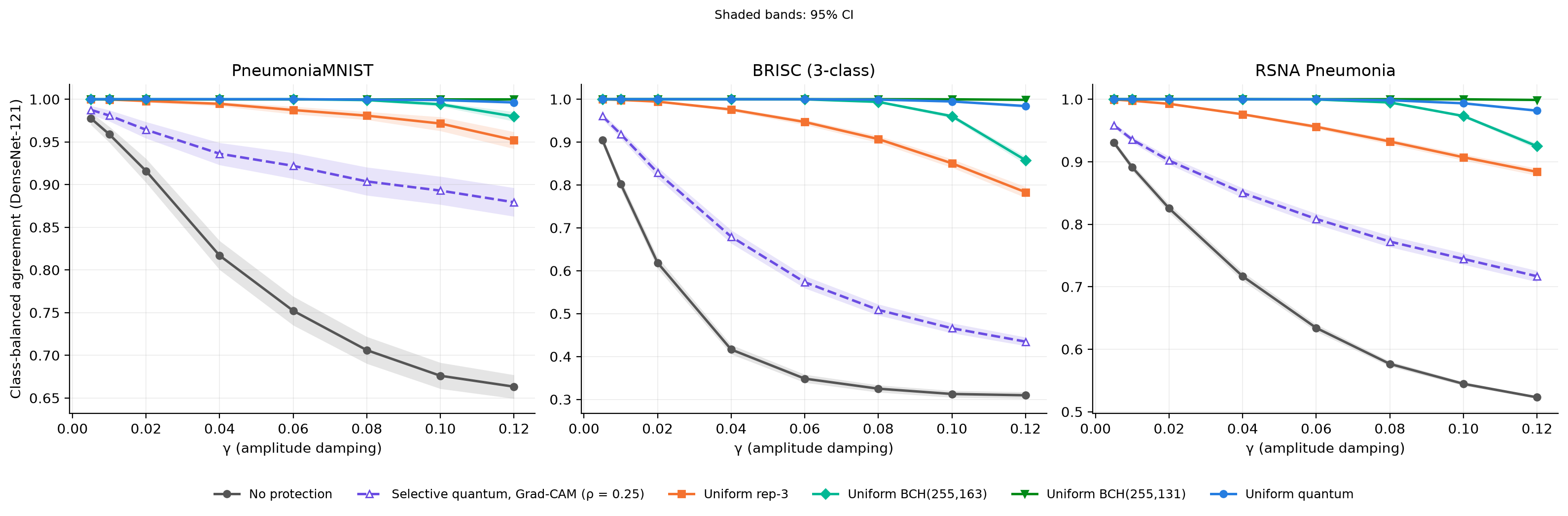}}{\figplaceholder{Upload cc\_test\_agreement\_vs\_gamma\_v2.png to the project.}}
\caption{Class-balanced agreement on the test images against the damping parameter $\gamma$ for six schemes, with the DenseNet-121 evaluator and $\lambda=0$. Shaded bands are 95\% bootstrap intervals.}\label{fig:gamma}
\end{figure}

Table~\ref{tab:image} gives the class-balanced agreement of the uniform schemes and of selective quantum protection at $\gamma=0.12$. Fig.~\ref{fig:cost} shows all schemes against their cost, and Fig.~\ref{fig:gamma} follows the main schemes over the noise range. With uniform $\mathrm{BCH}(255,131)$ the agreement is 0.9997 or above up to $\gamma=0.10$ and between 0.9985 and 1.000 at $\gamma=0.12$, over the three datasets and both evaluators, and 99.9\% of the blocks arrive intact. No test image changed its majority label over the 20 runs, at any noise level and with either evaluator. Of the image-runs at $\gamma=0.12$, 0 of 12,480, 24 of 17,200 and 87 of 89,920 changed their label with the primary evaluator. $\mathrm{BCH}(255,115)$, at $\kappa\approx 1.22$, rounds to 1.000 in every case. Uniform quantum protection reaches 0.996, 0.984 and 0.982 at about twelve times the extra qubits of $\mathrm{BCH}(255,131)$, which is about 6.6 times as many qubits in total, and with the primary evaluator 3 BRISC and 7 RSNA Pneumonia images changed their majority label. Selective quantum protection with Grad-CAM at $\rho=0.25$ costs about three times as much as $\mathrm{BCH}(255,131)$ and reaches 0.879, 0.435 and 0.717. Over the noise range and with the primary evaluator, uniform quantum protection stays at 0.998 or above up to $\gamma=0.08$ and lies between 0.993 and 0.999 at $\gamma=0.10$. Without protection the agreement is already down to 0.916, 0.619 and 0.825 at $\gamma=0.02$.

Uniform three-fold repetition, the weakest classical code, is ahead of selective quantum protection with Grad-CAM at $\rho=0.25$ by 0.073 [0.060, 0.085] on PneumoniaMNIST, 0.349 [0.336, 0.360] on BRISC and 0.167 [0.160, 0.173] on RSNA Pneumonia, at two thirds of the cost. Its interval against selection by either importance map excludes zero at every noise level, on all three datasets and with both evaluators.

The weaker $\mathrm{BCH}(255,163)$ code shows where the classical codes start to fail. With the primary evaluator it keeps the agreement above 0.99 up to $\gamma=0.08$ and loses ground above that, most on BRISC, where it falls to 0.858 at $\gamma=0.12$. At $\gamma=0.12$ its decoder reported a failure for 23,394 of 431,600 codewords on PneumoniaMNIST, 119,776 of 2,172,240 on BRISC and 510,952 of 9,183,800 on RSNA Pneumonia, or 5.4\%, 5.5\% and 5.6\%. The binomial value of Section~\ref{sec:classicalscheme} is 5.6\% for a full-length codeword. The shares are slightly lower where an image holds fewer codewords, which is consistent with the shortened last codeword of each image failing less often. For $\mathrm{BCH}(255,131)$ the counts are 227 of 535,840, 1,125 of 2,700,320 and 5,072 of 11,415,940, and for $\mathrm{BCH}(255,115)$ they are 10, 54 and 247. No decoder returned a wrong codeword in any scheme, dataset or noise level.

\begin{table}[t]
\centering
\caption{Primary analysis on the test images at $\gamma=0.12$ and $\lambda=0$. H1 is the class-balanced agreement of uniform $\mathrm{BCH}(255,131)$ minus that of selective quantum protection with Grad-CAM at $\rho=0.25$. H2 is uniform $\mathrm{BCH}(255,131)$ minus uniform quantum protection. Brackets give 95\% paired bootstrap intervals. The DenseNet-121 rows are the analysis fixed in advance, and the EfficientNet-B0 rows are secondary. The rows marked ``by patient'' resample the 1,835 patients of the RSNA Pneumonia test set with all their images and runs. They are an additional sensitivity analysis.}\label{tab:primary}
\begin{tabular}{@{}llll@{}}
\toprule
Dataset & Images & H1 & H2 \\
\midrule
\multicolumn{4}{@{}l}{\textit{DenseNet-121 (primary)}} \\
PneumoniaMNIST & 624 & 0.121 [0.104, 0.137] & 0.004 [0.002, 0.006] \\
BRISC & 860 & 0.564 [0.554, 0.574] & 0.014 [0.011, 0.018] \\
RSNA Pneumonia & 4,496 & 0.282 [0.273, 0.291] & 0.017 [0.015, 0.019] \\
\quad by patient & 1,835 & 0.282 [0.262, 0.304] & 0.017 [0.015, 0.020] \\
\midrule
\multicolumn{4}{@{}l}{\textit{EfficientNet-B0 (second)}} \\
PneumoniaMNIST & 624 & 0.190 [0.171, 0.208] & 0.007 [0.004, 0.010] \\
BRISC & 860 & 0.196 [0.181, 0.213] & 0.003 [0.002, 0.005] \\
RSNA Pneumonia & 4,496 & 0.135 [0.127, 0.143] & 0.014 [0.012, 0.016] \\
\quad by patient & 1,835 & 0.135 [0.120, 0.151] & 0.014 [0.012, 0.016] \\
\botrule
\end{tabular}
\end{table}

\begin{table}[t]
\centering
\caption{Class-balanced classifier agreement on the test images at $\gamma=0.12$ and $\lambda=0$, with 95\% bootstrap intervals. The cost $\kappa$ is the mean over images, given as a range where it differs between datasets. Selective quantum protection is at $\rho=0.25$.}\label{tab:image}
\footnotesize
\setlength{\tabcolsep}{3pt}
\begin{tabular}{@{}P{0.25\textwidth}llll@{}}
\toprule
Scheme & $\kappa$ & PneumoniaMNIST & BRISC & RSNA Pneumonia \\
\midrule
\multicolumn{5}{@{}l}{\textit{DenseNet-121 (primary)}} \\
No protection & 0 & 0.663 [0.649, 0.677] & 0.310 [0.302, 0.317] & 0.523 [0.521, 0.525] \\
Uniform $\mathrm{BCH}(255,163)$ & 0.57 & 0.980 [0.974, 0.985] & 0.858 [0.849, 0.866] & 0.925 [0.920, 0.929] \\
Uniform $\mathrm{BCH}(255,131)$ & 0.95--0.96 & 1.000 [1.000, 1.000] & 0.999 [0.998, 0.999] & 0.999 [0.999, 0.999] \\
Uniform $\mathrm{BCH}(255,115)$ & 1.22--1.23 & 1.000 [1.000, 1.000] & 1.000 [1.000, 1.000] & 1.000 [1.000, 1.000] \\
Uniform three-fold repetition & 2.0 & 0.952 [0.942, 0.962] & 0.783 [0.770, 0.796] & 0.884 [0.878, 0.889] \\
Uniform five-fold repetition & 4.0 & 0.995 [0.991, 0.997] & 0.978 [0.974, 0.982] & 0.977 [0.974, 0.979] \\
Selective quantum, Grad-CAM & 2.9--3.0 & 0.879 [0.863, 0.896] & 0.435 [0.425, 0.445] & 0.717 [0.708, 0.726] \\
Selective quantum, fixed map & 2.9--3.0 & 0.840 [0.822, 0.858] & 0.420 [0.409, 0.432] & 0.741 [0.732, 0.749] \\
Uniform quantum & 11.8--12.0 & 0.996 [0.994, 0.998] & 0.984 [0.980, 0.987] & 0.982 [0.980, 0.984] \\
\midrule
\multicolumn{5}{@{}l}{\textit{EfficientNet-B0 (second)}} \\
No protection & 0 & 0.564 [0.557, 0.571] & 0.352 [0.341, 0.362] & 0.702 [0.695, 0.710] \\
Uniform $\mathrm{BCH}(255,163)$ & 0.57 & 0.972 [0.965, 0.979] & 0.963 [0.957, 0.969] & 0.949 [0.946, 0.953] \\
Uniform $\mathrm{BCH}(255,131)$ & 0.95--0.96 & 1.000 [1.000, 1.000] & 1.000 [0.999, 1.000] & 0.999 [0.999, 0.999] \\
Uniform $\mathrm{BCH}(255,115)$ & 1.22--1.23 & 1.000 [1.000, 1.000] & 1.000 [1.000, 1.000] & 1.000 [1.000, 1.000] \\
Uniform three-fold repetition & 2.0 & 0.948 [0.938, 0.958] & 0.941 [0.933, 0.949] & 0.925 [0.921, 0.930] \\
Uniform five-fold repetition & 4.0 & 0.991 [0.987, 0.994] & 0.994 [0.992, 0.996] & 0.981 [0.978, 0.983] \\
Selective quantum, Grad-CAM & 2.9--3.0 & 0.809 [0.791, 0.829] & 0.803 [0.787, 0.819] & 0.864 [0.856, 0.872] \\
Selective quantum, fixed map & 2.9--3.0 & 0.797 [0.778, 0.816] & 0.757 [0.736, 0.776] & 0.898 [0.892, 0.905] \\
Uniform quantum & 11.8--12.0 & 0.993 [0.990, 0.996] & 0.996 [0.994, 0.998] & 0.985 [0.983, 0.987] \\
\botrule
\end{tabular}
\end{table}

\subsection{Does Block Selection Help?}\label{sec:selection}

Selection by an importance map remains better than selection by variance or at random when the protection is classical. At $\gamma=0.12$, Grad-CAM and the fixed map each beat variance and shuffle on every dataset, with selective three-fold repetition at $\kappa=1.0$ and with selective $\mathrm{BCH}(255,131)$ at $\kappa\approx 0.56$. With repetition the differences range from 0.077 to 0.228 with the primary evaluator and from 0.030 to 0.368 with the second. With $\mathrm{BCH}(255,131)$ they range from 0.059 to 0.368 and from 0.029 to 0.371. All 48 intervals exclude zero. The same order holds with the quantum code, where Grad-CAM selection at $\rho=0.25$ reaches 0.879, 0.435 and 0.717 with the primary evaluator, against 0.727, 0.324 and 0.537 for variance.

Against uniform protection with a lighter code of equal cost, selection did not pay with the primary evaluator (Table~\ref{tab:s1} and Fig.~\ref{fig:cost}). Of the 18 comparisons between a uniform scheme and a selective scheme guided by an importance map, 16 favor the uniform scheme with intervals above zero. The other two are on PneumoniaMNIST and involve Grad-CAM selection, with BCH codes at $\kappa\approx 0.56$ and with repetition codes at $\kappa=2$, and their intervals include zero. The gaps are largest on BRISC, where uniform $\mathrm{BCH}(255,163)$ is ahead of both importance maps by 0.14 to 0.15.

The second evaluator gives one exception. On RSNA Pneumonia, selection by the fixed map is ahead of the uniform scheme of equal cost in two comparisons, by 0.010 [0.006, 0.014] with BCH codes at $\kappa\approx 0.56$ and by 0.018 [0.014, 0.022] with repetition codes at $\kappa=2$. The agreement values behind these two differences are 0.959 against 0.949, and 0.943 against 0.925. The other 16 comparisons with this evaluator favor the uniform scheme. The exception is largest in PA films, where the two differences are 0.048 [0.039, 0.056] and 0.068 [0.058, 0.078], and for the repetition codes it also appears at $\gamma=0.10$. It does not appear with Grad-CAM selection, with the primary evaluator, or on the other two datasets. The film subgroups and the other secondary comparisons are exploratory, and their intervals are not adjusted for multiplicity.

At $\kappa\approx 1$ the question hardly arises. Uniform $\mathrm{BCH}(255,131)$ is ahead of selective three-fold repetition at the same cost in all 24 comparisons, by at least 0.084 [0.070, 0.100] against an importance map, and no selective scheme reaches its agreement. The highest selective values are 0.974 with the primary evaluator and 0.959 with the second.

\begin{table}[t]
\centering
\caption{Uniform scheme minus selective scheme of equal cost, for selection by the two importance maps, on the test images at $\gamma=0.12$ and $\lambda=0$. Brackets give 95\% paired bootstrap intervals. A negative value favors the selective scheme. The rows marked ``by patient'' give the RSNA Pneumonia interval when the 1,835 patients are resampled with all their images and runs, as an additional sensitivity analysis.}\label{tab:s1}
\scriptsize
\setlength{\tabcolsep}{2.5pt}
\begin{tabular}{@{}P{0.36\textwidth}llll@{}}
\toprule
Comparison & $\kappa$ & PneumoniaMNIST & BRISC & RSNA Pneumonia \\
\midrule
\multicolumn{5}{@{}l}{\textit{DenseNet-121 (primary)}} \\
$\mathrm{BCH}(255,163)$ $-$ selective $\mathrm{BCH}(255,131)$, Grad-CAM & 0.56 & 0.006 [$-0.001$, 0.015] & 0.151 [0.138, 0.165] & 0.074 [0.068, 0.080] \\
\quad same, RSNA Pneumonia by patient & & & & 0.074 [0.064, 0.085] \\
$\mathrm{BCH}(255,163)$ $-$ selective $\mathrm{BCH}(255,131)$, fixed map & 0.56 & 0.044 [0.031, 0.059] & 0.140 [0.125, 0.153] & 0.014 [0.009, 0.019] \\
\quad same, RSNA Pneumonia by patient & & & & 0.014 [0.009, 0.020] \\
$\mathrm{BCH}(255,131)$ $-$ selective three-fold, Grad-CAM & 1.0 & 0.084 [0.070, 0.100] & 0.496 [0.483, 0.507] & 0.228 [0.220, 0.237] \\
\quad same, RSNA Pneumonia by patient & & & & 0.228 [0.209, 0.249] \\
$\mathrm{BCH}(255,131)$ $-$ selective three-fold, fixed map & 1.0 & 0.127 [0.109, 0.145] & 0.494 [0.481, 0.506] & 0.190 [0.182, 0.198] \\
\quad same, RSNA Pneumonia by patient & & & & 0.190 [0.174, 0.208] \\
Three-fold $-$ selective five-fold, Grad-CAM & 2.0 & $-0.002$ [$-0.012$, 0.007] & 0.179 [0.166, 0.193] & 0.065 [0.059, 0.071] \\
\quad same, RSNA Pneumonia by patient & & & & 0.065 [0.056, 0.075] \\
Three-fold $-$ selective five-fold, fixed map & 2.0 & 0.030 [0.018, 0.041] & 0.159 [0.144, 0.171] & 0.012 [0.007, 0.017] \\
\quad same, RSNA Pneumonia by patient & & & & 0.012 [0.006, 0.019] \\
\midrule
\multicolumn{5}{@{}l}{\textit{EfficientNet-B0 (second)}} \\
$\mathrm{BCH}(255,163)$ $-$ selective $\mathrm{BCH}(255,131)$, Grad-CAM & 0.56 & 0.024 [0.013, 0.035] & 0.012 [0.004, 0.021] & 0.036 [0.030, 0.042] \\
\quad same, RSNA Pneumonia by patient & & & & 0.036 [0.029, 0.044] \\
$\mathrm{BCH}(255,163)$ $-$ selective $\mathrm{BCH}(255,131)$, fixed map & 0.56 & 0.048 [0.034, 0.062] & 0.028 [0.017, 0.039] & $-0.010$ [$-0.014$, $-0.006$] \\
\quad same, RSNA Pneumonia by patient & & & & $-0.010$ [$-0.014$, $-0.005$] \\
$\mathrm{BCH}(255,131)$ $-$ selective three-fold, Grad-CAM & 1.0 & 0.106 [0.091, 0.122] & 0.124 [0.110, 0.139] & 0.118 [0.111, 0.125] \\
\quad same, RSNA Pneumonia by patient & & & & 0.118 [0.105, 0.132] \\
$\mathrm{BCH}(255,131)$ $-$ selective three-fold, fixed map & 1.0 & 0.139 [0.121, 0.156] & 0.150 [0.134, 0.168] & 0.088 [0.083, 0.094] \\
\quad same, RSNA Pneumonia by patient & & & & 0.088 [0.080, 0.097] \\
Three-fold $-$ selective five-fold, Grad-CAM & 2.0 & 0.017 [0.007, 0.028] & 0.016 [0.005, 0.027] & 0.025 [0.020, 0.031] \\
\quad same, RSNA Pneumonia by patient & & & & 0.025 [0.018, 0.033] \\
Three-fold $-$ selective five-fold, fixed map & 2.0 & 0.046 [0.033, 0.058] & 0.033 [0.019, 0.046] & $-0.018$ [$-0.022$, $-0.014$] \\
\quad same, RSNA Pneumonia by patient & & & & $-0.018$ [$-0.024$, $-0.013$] \\
\botrule
\end{tabular}
\end{table}

\subsection{Block Fates}\label{sec:fates}

At $\gamma=0.12$ and without protection, between 9\% and 20\% of the blocks arrive intact, and more than half have altered bit strings that still pass the JPEG syntax check. Selective quantum protection at $\rho=0.25$ raises the intact share to between 33\% and 39\%. Uniform three-fold repetition, at a lower cost, raises it to between 78\% and 84\%, and uniform $\mathrm{BCH}(255,163)$ raises it to about 93\%. Uniform $\mathrm{BCH}(255,131)$ leaves 99.9\% of the blocks intact. That is more than uniform quantum protection, which leaves about 99\% intact and between 0.6\% and 0.9\% silently wrong.

\section{Discussion}\label{sec:discussion}

The outcome follows from Corollary~\ref{cor:bsc}. Once every qubit is measured in the $X$ basis, the link is a binary symmetric channel, and the only question is how well a code corrects independent bit flips at a given rate. A quantum code must also correct the errors that this readout never sees, and under $X$ readout that capability is paid for and not used (Remark~\ref{rem:coset}). At $\gamma=0.12$ the channel flips 3.1\% of the bits, its capacity is 0.80, and a code can in principle be reliable with 0.25 extra qubits per bit. The BCH codes used here are far from the best classical codes and already work at $\kappa\approx 1$. The quantum code operates at $\kappa\approx 11$.

The classical schemes are also simpler to build. They need single-qubit preparation and measurement only. The quantum code needs an encoding circuit with entangling gates, and noise in that circuit, which we did not model, would add to its failure rate.

These results bear on reports that a quantum code improves image transmission over a quantum channel relative to classical coding. The three-qubit code used in \cite{jayasinghe2025el,jayasinghe2025alg,jayasinghe2026cous} is the three-fold repetition code in quantum form, and our results agree that repetition performs well. They do not support the stronger claim that such a code beats a good classical code on the same channel. At $\gamma=0.12$ all three BCH codes reach a higher agreement than three-fold repetition at lower cost (Table~\ref{tab:image}). Two studies report the opposite order on a simulated quantum link, with the three-qubit code ahead of a rate-$1/3$ polar code \cite{jayasinghe2025icce,jayasinghe2025el}. Both give the rate of the polar code but not its block length or its decoding algorithm, so we cannot trace the difference. On the binary symmetric channel of this paper the order is the reverse for every block length and decoder we tried (Table~\ref{tab:codeword}). Where the channels are specified, the gains reported in such studies are measured between a quantum system on a probabilistic qubit channel and a classical system on a Gaussian channel at the same nominal signal-to-noise ratio (Table~\ref{tab:related}), and one study states that its two channel models are not assumed to be physically equivalent \cite[p.~10597]{jayasinghe2026ojcoms}. Such gains do not isolate the effect of the code. Corollary~\ref{cor:bsc} covers receivers that measure each qubit separately. It does not describe a receiver that applies a multi-qubit operation before the measurement, such as the inverse quantum Fourier transform that the receiver of the frequency-domain system applies before error correction and measurement \cite[Secs.~3 and~3.5.2]{jayasinghe2025alg}.
Our earlier study \cite{alhinai2026} reported higher PSNR and SSIM for variance-guided QLDPC protection than for classical LDPC and quantum polar baselines on a $64\times64$ grayscale test image. That study did not run a code or a decoder for its figures. Each scheme was represented by an effective error probability and a scaling rule, all schemes were assigned rate $1/2$, and errors were applied to the decoded image in the spatial domain \cite[Appendix~A]{alhinai2026}. The order of the schemes in that study therefore follows from its model. That study used a phenomenological error model and evaluated PSNR and SSIM, so its figures and ours are not on the same scale. In the present bitstream simulations, with the $[[144,12,12]]$ code itself and BP--OSD decoding, the tested classical schemes achieved higher classifier agreement at lower qubit cost (Table~\ref{tab:image}). Here we also examine whether local variance identifies the blocks most important for retaining a classifier's prediction. At $\gamma=0.12$ and the same selective QLDPC budget ($\rho=0.25$), Grad-CAM selection gave higher class-balanced agreement than variance-based selection on all three datasets with the primary evaluator. Uniform
$\mathrm{BCH}(255,131)$ coding achieved higher agreement than either selection rule while using fewer transmitted qubits.

Block selection answers a question that a good code largely removes. Choosing blocks matters when the available code is so costly that only part of the image can be covered, as with the quantum code. A classical code near $\kappa=1$ covers the whole image and leaves nothing to select. Below that cost the result is less uniform. At $\kappa\approx 0.56$, uniform coverage with a weaker code was at least as good as importance-guided coverage of part of the image with a stronger one when judged by the primary evaluator, and slightly worse on one dataset when judged by the second. Importance maps ranked blocks better than pixel variance throughout, so selection may matter in settings with a much tighter budget than those tested here.

None of this weakens the case for quantum codes where the payload is quantum. An unknown quantum state cannot be copied, so repetition is unavailable, and both error types must be corrected. For classical payloads the comparison should be made at equal qubit cost against a classical code on the same channel, and we suggest that future studies of quantum image transmission report it.

\section{Limitations}\label{sec:limitations}

The test splits are not strictly held out. Pilot runs with an ideal code, in which protected blocks arrive without error, used up to 200 test images per dataset before the evaluation metric, the concealment rule and the second evaluator were fixed. The quantum schemes, including two variants not reported here, were evaluated on the test splits before the classical schemes were specified. The hypotheses, the primary evaluator and the decision rule of the classical comparison were fixed before its run. No independent dataset was used.

The confidence intervals in the tables resample images. In RSNA Pneumonia the 4,496 test images come from 1,835 patients, and 719 of them contribute more than one image, so images of one patient are treated as independent. As a sensitivity analysis, we recomputed the RSNA Pneumonia intervals at $\gamma=0.12$ by resampling patients together with all their images and runs. The intervals of the agreement values are 1.0 to 2.5 times wider, and no conclusion changes (Tables~\ref{tab:primary} and~\ref{tab:s1}). With the primary evaluator H1 is 0.282 [0.262, 0.304] and H2 is 0.017 [0.015, 0.020]. With the second evaluator they are 0.135 [0.120, 0.151] and 0.014 [0.012, 0.016]. The two fixed-map exceptions of Section~\ref{sec:selection}, as uniform minus selective, remain below zero at $-0.010$ [$-0.014$, $-0.005$] and $-0.018$ [$-0.024$, $-0.013$]. The other ten differences of Table~\ref{tab:s1} on RSNA Pneumonia stay above zero. BRISC and PneumoniaMNIST carry no patient identifiers, so their intervals could not be recomputed in this way.

All images draw the errors of the quantum code from one pool of $10^{6}$ simulated codewords per noise level, and the intervals are conditional on that pool. At $\gamma\le 0.02$ the pool holds no failure, so every protected codeword arrives intact in the simulation, while the failure rate itself is known only to lie below its one-sided 95\% upper confidence limit of $3.0\times10^{-6}$ (Section~\ref{sec:pl}). An image with $n_{\mathrm{cw}}$ codewords holds at least one failed codeword with probability $1-(1-P)^{n_{\mathrm{cw}}}$ at a codeword failure rate $P$. Raising the rate from the pool estimate $\hat{P}_L$ to the upper limit $U$ of its 95\% interval raises this probability by
\begin{equation}
\delta=(1-\hat{P}_L)^{n_{\mathrm{cw}}}-(1-U)^{n_{\mathrm{cw}}}. \label{eq:poolbound}
\end{equation}
Eq.~\eqref{eq:poolbound} measures how many more image-runs hold a first failed codeword. It bounds the fall in agreement only where the pool holds no failure, because every change of label then needs a first failed codeword. At $\gamma\le 0.02$, where $\hat{P}_L=0$ and $U=3.0\times10^{-6}$, the class-balanced agreement of uniform quantum protection could therefore fall by at most 0.006. A BRISC image, for example, holds 1,830 codewords on average, which gives $\delta\approx 0.0055$. At higher noise levels most image-runs already hold a failed codeword, and a further failed codeword can change the label of such a run, so \eqref{eq:poolbound} is not a bound there. A label can change only if at least one additional codeword fails, which has probability
\begin{equation}
\delta'=1-\left(1-(U-\hat{P}_L)\right)^{n_{\mathrm{cw}}}, \label{eq:poolbound2}
\end{equation}
and the class-balanced mean of $\delta'$ over the test images bounds the fall in agreement. This bound is loose, because most failed codewords leave the label unchanged. On RSNA Pneumonia at $\gamma=0.12$ about 90\% of the image-runs hold a failed codeword, and the agreement is 0.982. With $U$ the upper limit of the two-sided 95\% interval, the bound \eqref{eq:poolbound2} at $\gamma=0.12$ is 0.040, 0.134 and 0.111 for uniform quantum protection on PneumoniaMNIST, BRISC and RSNA Pneumonia. For selective quantum protection with Grad-CAM at $\rho=0.25$, which sends about a quarter as many codewords, it is 0.010, 0.035 and 0.029. Both are smaller at every lower noise level. The bound assumes that the flip patterns of failed codewords do not depend on the failure rate. A first-order estimate, which scales the observed loss of uniform quantum protection by $(U-\hat{P}_L)/\hat{P}_L$, is at most 0.0009 over all datasets, noise levels and evaluators. It is an estimate and not a bound. The lower limit of the interval lies closer to $\hat{P}_L$ than the upper limit, so a failure rate at the lower limit can raise the agreement by no more than these bounds. Neither hypothesis depends on the pool. The bound for the selective scheme is below every H1 difference in Table~\ref{tab:primary}, and H2 holds even for a quantum code with perfect agreement. This is an additional analysis.

The BCH codes are packed across block boundaries, and the quantum code is packed block by block. Without its padding the quantum code would cost 11 extra qubits per payload bit in place of 11.8 to 12.0, which does not change the order of the costs. The agreement of the quantum code with stream packing was not measured. Even a packed quantum scheme with perfect agreement would leave H2 supported, because uniform $\mathrm{BCH}(255,131)$ is within 0.002 of perfect agreement at 0.95 extra qubits per bit and the margin of H2 is 0.01.

The readout is assumed error-free and the noise is damping only. With a readout flip probability $q$, the failure rate of the quantum code was measured at the codeword level (Section~\ref{sec:pl}), and for the classical codes independent readout flips change the flip probability to $p_u(1-q)+(1-p_u)q$. No image was transmitted with readout errors or with $\lambda>0$.

One quantum code and one decoder were tested. Other QLDPC codes, or a decoder designed for one error type, could narrow the gap. Longer or stronger classical codes would widen it. Soft-decision decoding is not available with this receiver, which obtains one hard bit per qubit.

The transmitter sends classical codewords as product states and the receiver measures single qubits in a fixed basis. Other signal states and collective measurements are not covered \cite{holevo1998}.

The source coder is JPEG with restart markers, in which one flipped bit can corrupt a block. A more error-tolerant source coder would change the agreement values of the weaker schemes. Agreement is judged by two classifiers and not by radiologists, and a retained prediction can be a wrong one: the primary evaluator is 78.4\% accurate on the RSNA Pneumonia reference images (Table~\ref{tab:clean}). The agreement of the weaker schemes also depends on the evaluator. Selective quantum protection with Grad-CAM on BRISC scores 0.435 with the primary evaluator and 0.803 with the second, while H1 and H2 hold with both (Table~\ref{tab:primary}).

\section{Conclusion}\label{sec:conclusion}

For classical image bits sent over a damping channel with fixed $X$-basis readout, the quantum link is a binary symmetric channel, and classical codes protected the images at least as well as the $[[144,12,12]]$ quantum code at a fraction of its qubit cost. On the test sets of three medical datasets at $\gamma=0.12$, a BCH code with 0.95 extra qubits per payload bit kept the class-balanced classifier agreement above 0.998, where full quantum protection costs about 12 and reached between 0.982 and 0.996. Selective quantum protection at about 3 extra qubits per bit reached between 0.435 and 0.879. Importance maps chose blocks better than pixel variance with every code. Selection was not better than uniform protection with a classical code of equal cost when judged by the primary evaluator, and it was better by at most 0.02 on one whole test set when judged by the second, with larger differences of up to 0.07 in its PA films, a secondary subgroup. The test images had been used in earlier experiments of this study, so these results are not an independent confirmation.

\begin{acks}
The authors would like to thank Sultan Qaboos University for their support.
\end{acks}

\bibliographystyle{ACM-Reference-Format}
\bibliography{sn-bibliography}

\end{document}